# Robust diffractive optical inference through coupling-aware design

Borui Xu[1,2], Ruqiao Xia[1], Jie Deng[1], Ziyu Wang[1], Jielin Sun[3], Haishan Xu[4], Yiyong Mai[4*], Hong Liu[1,5,6*]

[1]Institute of Materials Research and Engineering (IMRE), Agency for Science, Technology and Research (A*STAR), 2 Fusionopolis Way, #08-03, Innovis, Singapore 138634, Singapore
[2]School of Biomedical Engineering, Shanghai Jiao Tong University, Shanghai 200240, China
[3]Institute of Translational Medicine, Shanghai Jiao Tong University, Shanghai 200240, China
[4]State Key Laboratory of Synergistic Chem-Bio Synthesis, School of Chemistry and Chemical Engineering, Shanghai Key Laboratory of Electrical Insulation and Thermal Ageing, Shanghai Jiao Tong University, Shanghai 200240, China
[5]Department of Materials Science and Engineering, National University of Singapore, 9 Engineering Drive 1, #03-09, EA, Singapore 117575, Singapore
[6]School of Materials Science and Engineering, Nanyang Technological University, 50 Nanyang Avenue, Singapore 639798, Singapore

*Correspondence: mai@sjtu.edu.cn; liu_hong@a-star.edu.sg

## Abstract

Diffractive optical neural networks (DONNs) enable passive, parallel optical inference, yet remain vulnerable to input degradations unseen during training. Conventional cell-wise approximation neglects inter-element coupling, introducing a model–physics mismatch that can exacerbate this vulnerability. Here, we develop a robust DONN (R-DONN) by incorporating coupling-aware modulation blocks into end-to-end optimization. The blocks account for inter-element coupling by mapping overlapping structural patches to complex optical response. Despite being trained exclusively on ideal inputs, the R-DONN achieves 87.5% classification accuracy under unseen holographic degradation, compared with 63.3% for the conventional design. This advantage extends to Gaussian noise, blur, and phase noise, with the mean clean-normalized robustness score increasing from 0.85 to 0.93. Experiments further demonstrate higher classification accuracy, greater detector contrast, and lower background interference. These results establish coupling-aware design as a route to robust diffractive optical inference without degradation-specific training.

## Introduction

Diffractive optical neural networks (DONNs) encode learned transformations into one or more spatially patterned layers and perform inference through optical diffraction and interference. Once fabricated, passive DONNs process spatial information in parallel without active switching within the diffractive layers, offering a path toward low-latency, energy-efficient optical inference[1–5]. Since the first experimental demonstration of diffractive deep neural networks, the platform has expanded to multiplexing classification[6–9], nonlinear encoding[10,11] and integrated on-chip implementations[12–18].

Enhancing the robustness of DONNs to input perturbations and implementation errors is essential for reliable optical inference. Perturbation-aware training has been widely explored to improve robustness by explicitly incorporating anticipated fabrication imperfections, misalignments, or input degradations into the optimization process[19–23]. Other efforts have focused on promoting intrinsically robust optical designs through alternative training strategies[24–26]. Despite their effectiveness in improving robustness, these approaches do not directly address inaccuracies in the underlying physical forward model, which can lead to discrepancies between the designed and actual optical response of fabricated structures.

In DONNs designed using conventional cell-wise approximation, each diffractive element is treated as an independent phase modulator, neglecting the influence of neighboring structures. This approximation becomes inadequate in task-optimized layers with abrupt structural variations, where inter-element coupling modifies both the amplitude and phase responses[27,28]. The resulting model–physics mismatch can distort the optimized optical response and reduce classification margins, potentially worsening vulnerability to input degradations absent from training. This motivates a complementary approach that addresses this mismatch by incorporating inter-element coupling into a differentiable forward model for end-to-end optimization. Recent advances in neighborhood-aware neural optical-response prediction[28–30] and differentiable photonic optimization[31,32] provide the foundation for investigating whether coupling-aware design can enhance the robustness of DONNs to input degradations unseen during training.

Here, we introduce a coupling-aware diffractive optical neural network (R-DONN) for robust inference under unseen input degradations. The R-DONN incorporates differentiable modulation blocks that map overlapping structural patches to complex optical response, accounting for inter-element coupling during end-to-end optimization. The R-DONN and a conventional DONN with the same architecture were trained exclusively on ideal inputs. Under unseen holographic degradation, the R-DONN achieved higher classification accuracy in five-class simulations (87.5% versus 63.3%) and in a separate three-class experiment (73.3% versus 53.3%). Its robustness advantage also extends to Gaussian noise, Gaussian blur, and phase noise. These results establish forward-model fidelity as an important design consideration for robust diffractive optical inference without degradation-specific training.

# Results

## Coupling-aware design of the R-DONN

Figure 1 illustrates the principle of coupling-aware design for robust diffractive optical inference. A DONN comprises $N$ cascaded diffractive layers, whose trainable height profiles modulate the optical field as it propagates through the network. In the conventional DONN (C-DONN), each height pixel is treated independently and assigned a cell-wise, phase-only modulation $W_k^{\mathrm{C}} = \exp(i\varphi_k)$, where $\varphi_k = 2\pi(n-1)H_k/\lambda$ (Fig. 1a). This height-only mapping assumes unit amplitude and that the complex optical response of a pixel is determined solely by its own height. In strongly nonuniform diffractive layers, however, inter-element coupling modifies the local electromagnetic response, producing both amplitude variations and phase deviations relative to this independent-pixel prediction. As further shown by the context-radius analysis in Supplementary Note 1, the complex response of a fixed target pixel changes systematically as additional neighboring structural rings are introduced, directly demonstrating that the response cannot, in general, be determined from the target-pixel height alone. Such neighbor-induced response variations are particularly important in task-optimized DONNs: a nearest-neighbor analysis shows that their structural variation is 2.5–2.7 times greater than that of representative holographic and diffractive-lens structures (Supplementary Note 2). In these highly nonuniform layers, coupling-induced modeling errors can propagate through successive diffractive layers, distorting the detector-plane field.

As illustrated in Fig. 1b, the R-DONN retains the same multilayer architecture but replaces the independent cell-wise phase assignment with a differentiable coupling-aware forward model $G$ trained on full-wave simulations. For each layer $k$, $G$ maps local structural patches $S_k$ to the complex modulation $W_k^{\mathrm{R}} = G(S_k) = A_k \exp(i\varphi_k)$. The R-DONN therefore does not introduce amplitude and phase as separate empirical corrections; instead, its forward model predicts the environment-dependent complex response $A \exp(i\phi)$ generated by the local structural neighborhood. The model consists of a bank of position-specific predictors that accounts for the finite boundaries of the diffractive layer and is shared across all diffractive layers. Combining this prediction with diffraction propagation enables end-to-end optimization of the physical height profiles while retaining neighbor-dependent optical interactions. To enable a controlled comparison, the C-DONN and R-DONN share the same architecture, physical parameters, propagation model, and training settings and differ only in how $W_k$ is calculated. Both networks are trained exclusively on ideal input patterns, without exposure to any degradation used for subsequent evaluation. Unless otherwise stated, both designs are numerically compared under the same coupling-aware evaluation framework.

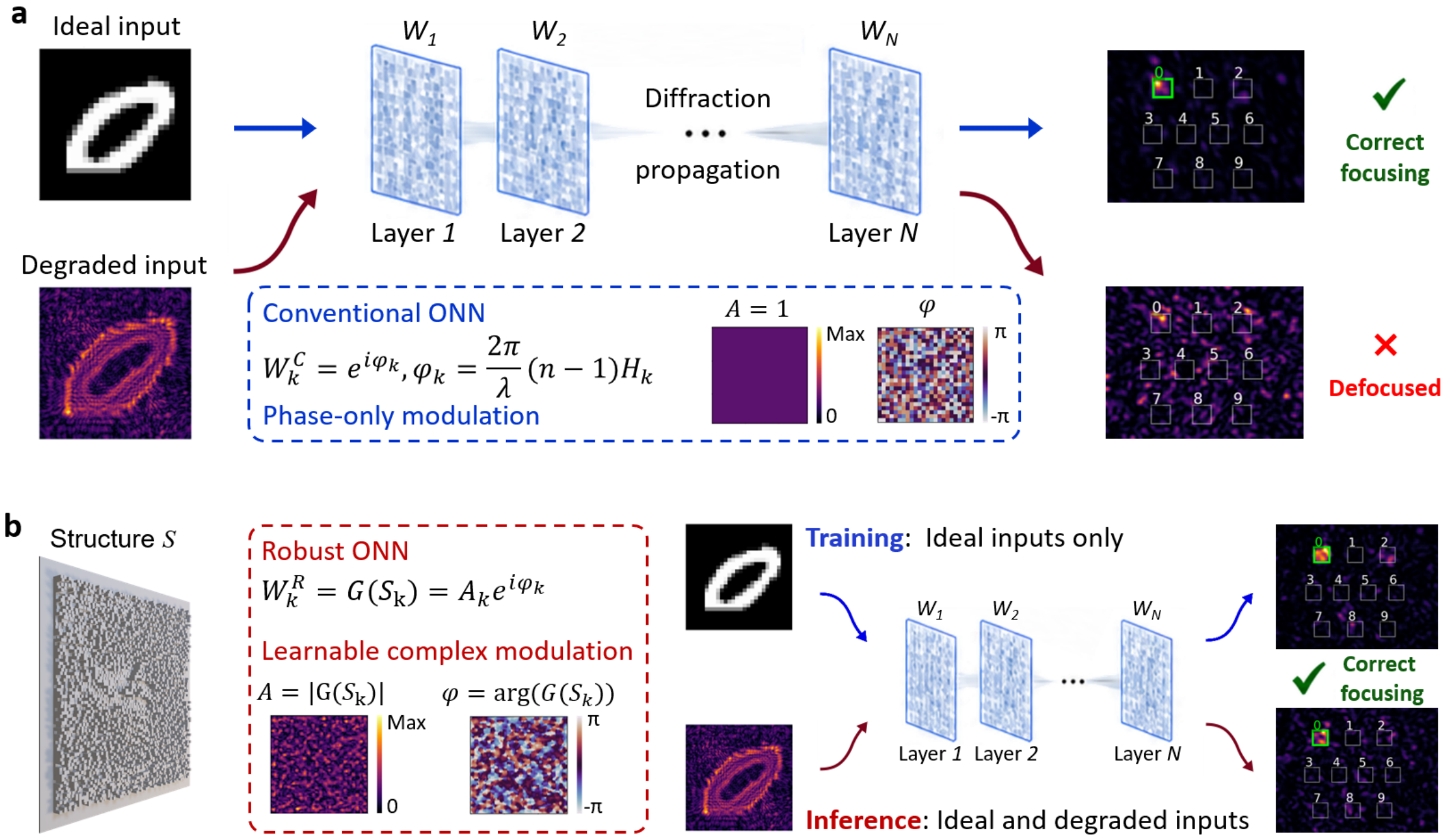

**Fig. 1 | Principle of coupling-aware design for robust diffractive optical inference. a**, Conventional DONNs assign each unit cell an independent phase modulation, $W_k = e^{i\phi_k}$ , without accounting for its local structural environment. **b**, R-DONN replaces this mapping with a coupling-aware forward model, $W_k = G(S_k) = A_k e^{i\phi_k}$ , trained on full-wave simulations to predict neighborhood-dependent complex modulations for end-to-end optimization.

The R-DONN is constructed from cascaded coupling-aware modulation blocks that combine structure-dependent complex modulation with free-space diffraction propagation (Fig. 2a). At each layer, the physical structure $S_k$ is decomposed into local patches and processed by the coupling-aware forward model $G$ to obtain the complex modulation $W_k = G(S_k)$. This modulation is applied to the incident field and then propagated to the next layer, establishing a differentiable optical path from the physical height profiles to the detector-plane field and enabling end-to-end optimization of all diffractive layers. The same model $G$, trained from full-wave electromagnetic responses[32], is reused across the network. As shown in Fig. 2b, the height profile is decomposed into overlapping local structural patches $S_{ij}^{\mathrm{local}}$, each containing a target pixel and its surrounding environment. A position-specific predictor, selected according to the target pixel's location relative to the finite layer boundary, maps each structural patch to a complex near-field patch $E_{ij}^{\mathrm{patch}}$. Although the structural inputs overlap, each output contains only the field region associated with its target pixel; the resulting nonoverlapping real and imaginary field patches are therefore assembled directly into the full near-field response. Conditioning each prediction on neighboring pixels captures near-field coupling and structure-dependent amplitude and phase variations that are absent from independent cell-wise phase mapping. Supplementary Note 1 details the full-wave training data, predictor architecture, boundary treatment, patch extraction, and field-assembly procedure.

We first quantified the fidelity of the predicted complex response for diffractive-layer structures representative of DONNs. Because random height profiles exhibit local structural variations comparable in magnitude to those of the optimized DONN layers, as quantified in Supplementary Note 2, we evaluated 50 independently generated random full-layer height profiles using full-wave finite-difference time-domain (FDTD) simulations, the forward model, and conventional cell-wise mapping. A representative example is shown in Fig. 2c. For the representative structure, the coupling-aware forward model reproduces both the nonuniform amplitude distribution and the spatial phase variations observed in the FDTD result. By contrast, cell-wise mapping assigns unit amplitude and determines the phase solely from the height of each pixel. It therefore cannot capture the neighbor-induced modifications of the local complex response, which appear as both amplitude variations and phase deviations relative to the height-only prediction. To assess how these near-field modeling errors affect the downstream optical response, the three complex near fields were propagated over $5\,\mu\mathrm{m}$ to a common observation plane (Fig. 2d). Statistical analysis across all 50 structures, using the corresponding FDTD fields as the reference, shows that the forward model substantially improves prediction fidelity. It yields a mean near-field complex-field MSE of $0.248 \pm 0.016$ and a mean propagated-plane intensity MSE of $0.00216 \pm 0.00068$, compared with $1.139 \pm 0.022$ and $0.02142 \pm 0.00413$, respectively, for cell-wise mapping. The agreement in both the near-field complex response and the propagated intensity demonstrates that accounting for the local structural environment substantially improves forward-model fidelity by capturing the neighbor-induced amplitude and phase deviations that are absent from independent height-only mapping. These results establish the patch-based surrogate as an efficient means of incorporating inter-element coupling into differentiable optical design without requiring full-wave simulations at every optimization step. We next examine whether the resulting improvement in forward-model fidelity enhances robustness to unseen input degradation.

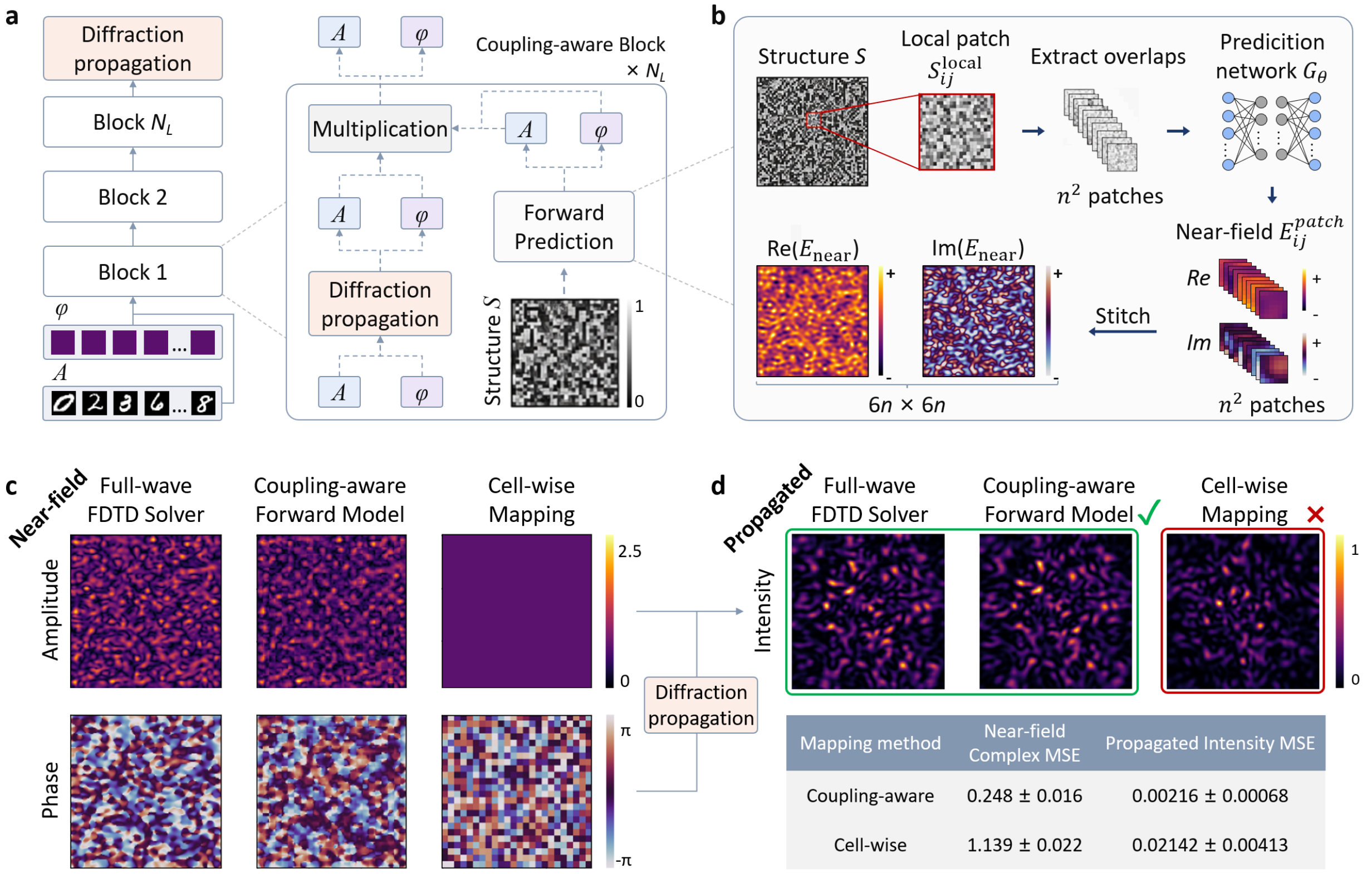

| Mapping method | Near-field Complex MSE | Propagated Intensity MSE |
| --- | --- | --- |
| Coupling-aware | 0.248 ± 0.016 | 0.00216 ± 0.00068 |
| Cell-wise | 1.139 ± 0.022 | 0.02142 ± 0.00413 |

**Fig. 2 | Coupling-aware architecture and forward modeling of the R-DONN. a**, R-DONN architecture with cascaded modulation blocks combining diffraction propagation and structure-dependent complex modulation. **b**, Coupling-aware forward model that maps overlapping structural patches to complex near-field patches and assembles the predicted patches into the full-layer response. **c**, Representative near-field amplitude and phase obtained from full-wave FDTD simulation, coupling-aware forward model, and conventional cell-wise mapping. **d**, Corresponding intensity distributions after $5\,\mu$m of diffraction propagation, evaluated by the MSE over 50 independently generated full-layer structures, reported as mean ± standard deviation with FDTD as the reference.

## Numerical validation under diverse unseen input degradations

To investigate the effect of forward-model fidelity on robustness to unseen input degradations, we optimized matched two-layer R-DONN and C-DONN classifiers to recognize five MNIST digits: 0, 2, 3, 6, and 8 (Fig. 3a). Each diffractive layer contained $72 \times 72$ trainable height pixels, parameterized by IP-Dip height pixels with a lateral size of 400 nm and a height range of 0–800 nm. At the operating wavelength of $\lambda = 450$ nm, the IP-Dip refractive index of $n = 1.566$ makes this height range span an analytical phase delay of approximately 0–$2\pi$[33,34]. The layers were separated by $15\lambda$, and the detector plane was positioned $60\lambda$ after the second layer. We trained the DONNs on 4,000 ideal MNIST patterns and evaluated their clean-input classification accuracy on a separate set of 1,000 ideal patterns, with 800 training and 200 validation patterns per class. After model selection, we evaluated inference robustness using degraded versions of the same 1,000 validation patterns. The degradations included holographic reconstruction, Gaussian noise, Gaussian blur, and phase noise. The original binarized $28 \times 28$ MNIST patterns were resized to $432 \times 432$ by bicubic interpolation and used directly as the input-field amplitude with uniform zero phase. DONN optimization involved no post-resize amplitude normalization, input degradation, or data augmentation.

Both networks were trained to reproduce a class-specific target intensity profile at the output plane. The target had unit intensity within the detector square assigned to the ground-truth class and zero intensity elsewhere. The loss was the mean squared error between this target and the unnormalized predicted intensity over the full output plane,

$$\mathcal{L}_I = \frac{1}{P}\sum_{p=1}^{P}\left[I_p - I_p^{\text{target}}\right]^2$$

where $P$ includes all output-plane samples, both inside and outside the five detector regions. The loss therefore penalizes energy delivered to an incorrect detector as well as residual intensity in the surrounding background. The R-DONN was optimized with the coupling-aware formulation and selected by its coupling-aware validation loss, whereas the C-DONN was optimized with the cell-wise formulation and selected by its cell-wise validation loss. For diagnostic comparison, each C-DONN checkpoint was also reevaluated with the forward model, although this reevaluated loss was excluded from backpropagation or checkpoint selection. At every epoch, validation accuracy was calculated with the forward model for both designs.

As shown in Fig. 3b, both networks converge under their respective optimization models. At the selected checkpoints, the R-DONN had a coupling-aware loss of $1.9732\times10^{-3}$, while the C-DONN had a slightly lower cell-wise loss of $1.8586\times10^{-3}$. Reevaluating the same C-DONN structure with the forward model, however, increased its loss to $1.2441\times10^{-2}$—approximately 6.7 times its cell-wise value and 6.3 times the coupling-aware loss of the R-DONN. The corresponding ideal-input validation accuracies, evaluated with the forward model, were 91.5% for the R-DONN and 82.3% for the C-DONN. Thus, the lower loss achieved under cell-wise optimization does not translate into a superior optical response when inter-element coupling is considered. The discrepancy between the cell-wise and coupling-aware evaluations highlights the model–physics mismatch introduced by neglecting inter-element coupling.

To evaluate inference under physically motivated input degradation, we designed a dedicated holographic diffractive input element for each of the same 1,000 validation patterns used for clean-input evaluation. The trained inverse module generated each element to reconstruct its corresponding digit at a plane $20\lambda$ downstream, coincident with the input plane of the first DONN layer (Fig. 3c). Because of the finite modulation capability of the holographic layer, the reconstructed fields depart from the ideal resized-amplitude, uniform-phase inputs and contain speckle, background energy, amplitude distortion, and nonuniform phase. The complete reconstructed complex field was supplied directly to the first DONN layer without power normalization. The R-DONN and C-DONN received identical holographically reconstructed fields, which were then propagated through the two diffractive layers, and the detector-plane intensity distribution determined the predicted class.

On holographically degraded inputs, the R-DONN achieved a classification accuracy of 87.5%, compared with 63.3% for the C-DONN (Fig. 3d), corresponding to an improvement of 24.2 percentage points. Relative to their respective clean-input accuracies, performance decreased by only 4.0 percentage points, compared with 19.0 percentage points for the C-DONN. The confusion matrices show that the R-DONN produces more correct predictions across all five classes, indicating that the performance gain is not dominated by a single digit category. The detector-plane fields further reveal the distinct classification behaviors of the two networks (Fig. 3e,f). For detector $c$, the displayed energy fraction is $\eta_c = I_c / \sum_{j=1}^{5} I_j$, where $I_c$ is the intensity integrated over detector region $c$; the detector with the largest integrated energy determines the predicted class. For inputs correctly classified by both networks (Fig. 3e), the R-DONN shows a greater separation between the correct and competing detectors. In the representative cases in Fig. 3f, the R-DONN retains its strongest response at the correct detector, whereas the C-DONN redirects sufficient energy to an incorrect detector, resulting in a misclassification. The corresponding C-DONN intensity maps also exhibit a stronger parasitic background. Together, the confusion matrices and representative detector-plane fields indicate that coupling-aware optimization enables the R-DONN to preserve more discriminative output responses under unseen holographic degradation, despite being trained exclusively on ideal inputs.

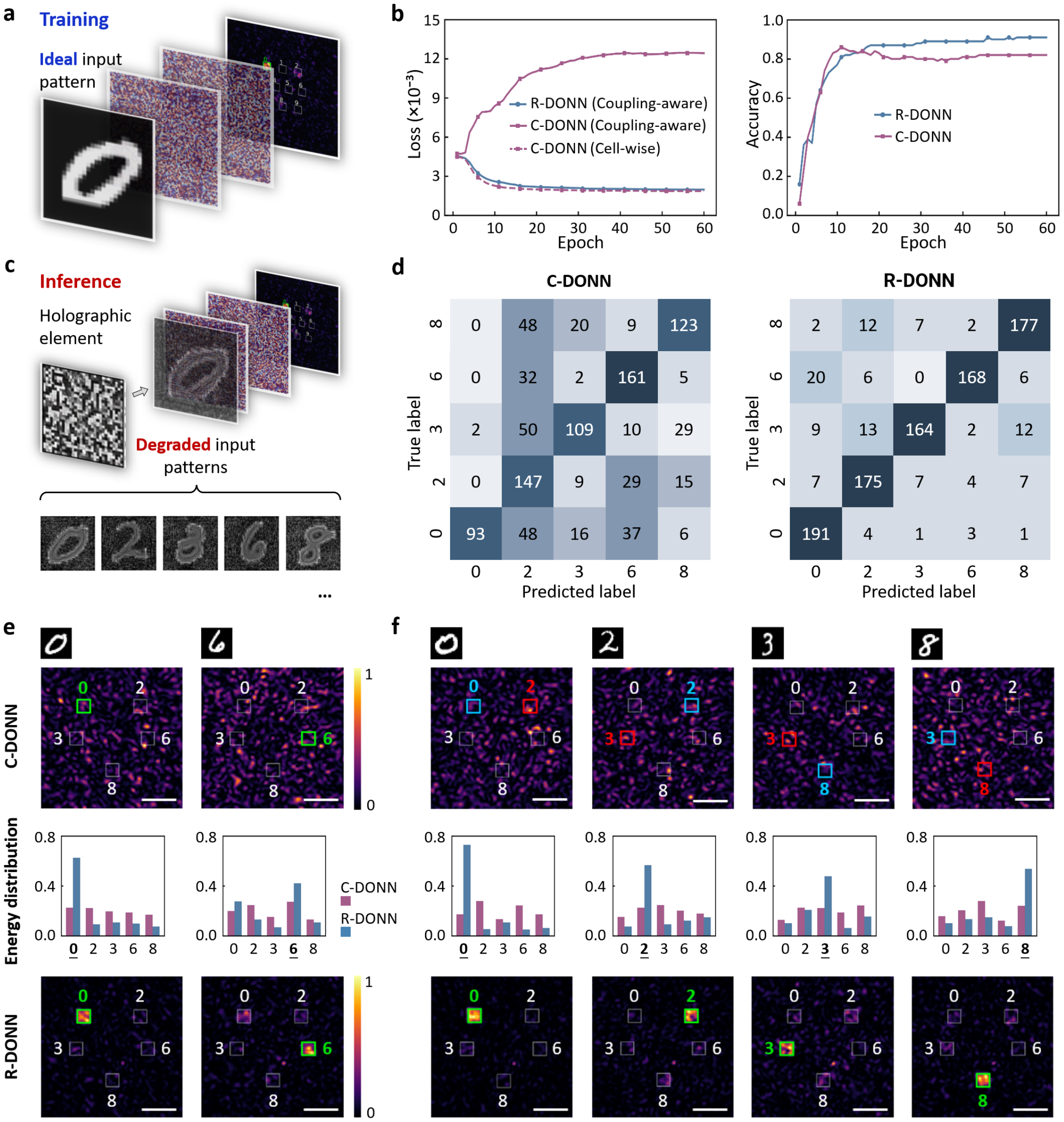

**Fig. 3 | Numerical validation under holographically degraded inputs.** **a**, Matched two-layer R-DONN and C-DONN classifiers trained on ideal MNIST patterns from classes 0, 2, 3, 6, and 8. **b**, Intensity-profile losses and validation accuracy. The C-DONN trajectory is also reevaluated with the coupling-aware forward model without backpropagation; both validation accuracies use this model. **c**, Inference with holographically degraded inputs. For each input pattern, an individually designed holographic element reconstructs the complete complex field. **d**, Confusion matrices for inference on holographically degraded inputs, yielding classification accuracies of 63.3% for the C-DONN and 87.5% for the R-DONN. **e**, Representative inputs correctly classified by both networks, with greater detector-response separation in the R-DONN. **f**, Representative inputs correctly classified only by the R-DONN. Detector-energy fractions are normalized over the five detector regions. Scale bar is 5 μm.

To assess robustness beyond holographic degradation, we evaluated both designs on the same 1,000 validation patterns after applying Gaussian noise, Gaussian blur, or phase noise. For each degradation condition, both designs were presented with identical degraded fields and evaluated with the same forward model. For an ideal input amplitude $A_0(x,y)$, Gaussian noise was applied as

$$A_\sigma(x,y) = \text{clip}\,[A_0(x,y) + \epsilon(x,y), 0,1], \qquad \epsilon(x,y) \sim \mathcal{N}(0,\sigma^2),$$

whereas Gaussian blur was generated by convolving $A_0$ with an isotropic Gaussian kernel of standard deviation $\sigma$ pixels and kernel size $2\lceil 3\sigma \rceil + 1$, followed by clipping to [0,1]. Phase noise was applied directly to the complex input field as

$$E_\sigma(x,y) = E_0(x,y) \exp\,[i\delta\phi(x,y)], \qquad \delta\phi(x,y) \sim \mathcal{N}(0,\sigma^2),$$

with $\sigma$ expressed in radians. Figure 4a shows representative examples under Gaussian noise and blur and phase distributions under phase noise at mild, moderate, and severe levels: $\sigma = 0.1/0.25/0.5$, $\sigma = 1.0/2.5/5.0$ pixels, and $\sigma_\phi = 0.5/1.5/\pi$ rad, respectively.

The complete degradation sweeps comprised ten nonzero strengths per degradation: $\sigma \in [0.025, 0.50]$ for Gaussian noise; $\sigma \in [0.3, 5.0]$ pixels for Gaussian blur; and $\sigma \in [0.05, \pi]$ rad for phase noise (Fig. 4b). On clean inputs, the R-DONN and C-DONN achieved accuracies of 91.5% and 82.3%, respectively. The R-DONN consistently outperformed the C-DONN across all three degradation sweeps. At the highest Gaussian noise level ($\sigma = 0.5$), it achieved an accuracy of 84.5%, compared with 63.2% for the C-DONN. Under severe blur ($\sigma = 5.0$ pixels), the corresponding accuracies were 52.4% and 22.9%, respectively. The R-DONN was also less sensitive to phase perturbations over most of the evaluated range, retaining 89.1% accuracy at $\sigma = 1.5$ rad compared with 62.4% for the C-DONN. To summarize performance across severity levels, the mean corruption accuracy for model m and degradation type $d$ was defined as

$$\text{MCA}_{m,d} = \frac{1}{L} \sum_{\ell=1}^{L} a_{m,d}\,(s_\ell),$$

where $a_{m,d}(s_\ell)$ is the accuracy at nonzero strength $s_\ell$ and $L = 10$. The clean-normalized robustness score was defined as $\text{CNRS}_{m,d} = \text{MCA}_{m,d} / a_{m,\text{clean}}$. Here, $a_{m,\text{clean}}$ denotes the classification accuracy of model $m$ on the same evaluation set without input degradation. Under Gaussian noise, Gaussian blur, and phase noise, the R-DONN achieved MCAs of 89.2%, 83.1%, and 82.0%, respectively, compared with 77.2%, 63.5%, and 68.7% for the C-DONN (Fig. 4c). With equal weighting across the three degradation types, the R-DONN increased the mean MCA from 69.8% for the C-DONN to 84.8%, while the mean clean-normalized robustness score increased from 0.85 to 0.93. The robustness advantage of coupling-aware design is therefore not confined to the holographic degradation in Fig. 3, but extends to previously unseen amplitude- and phase-domain perturbations with distinct statistical characteristics.

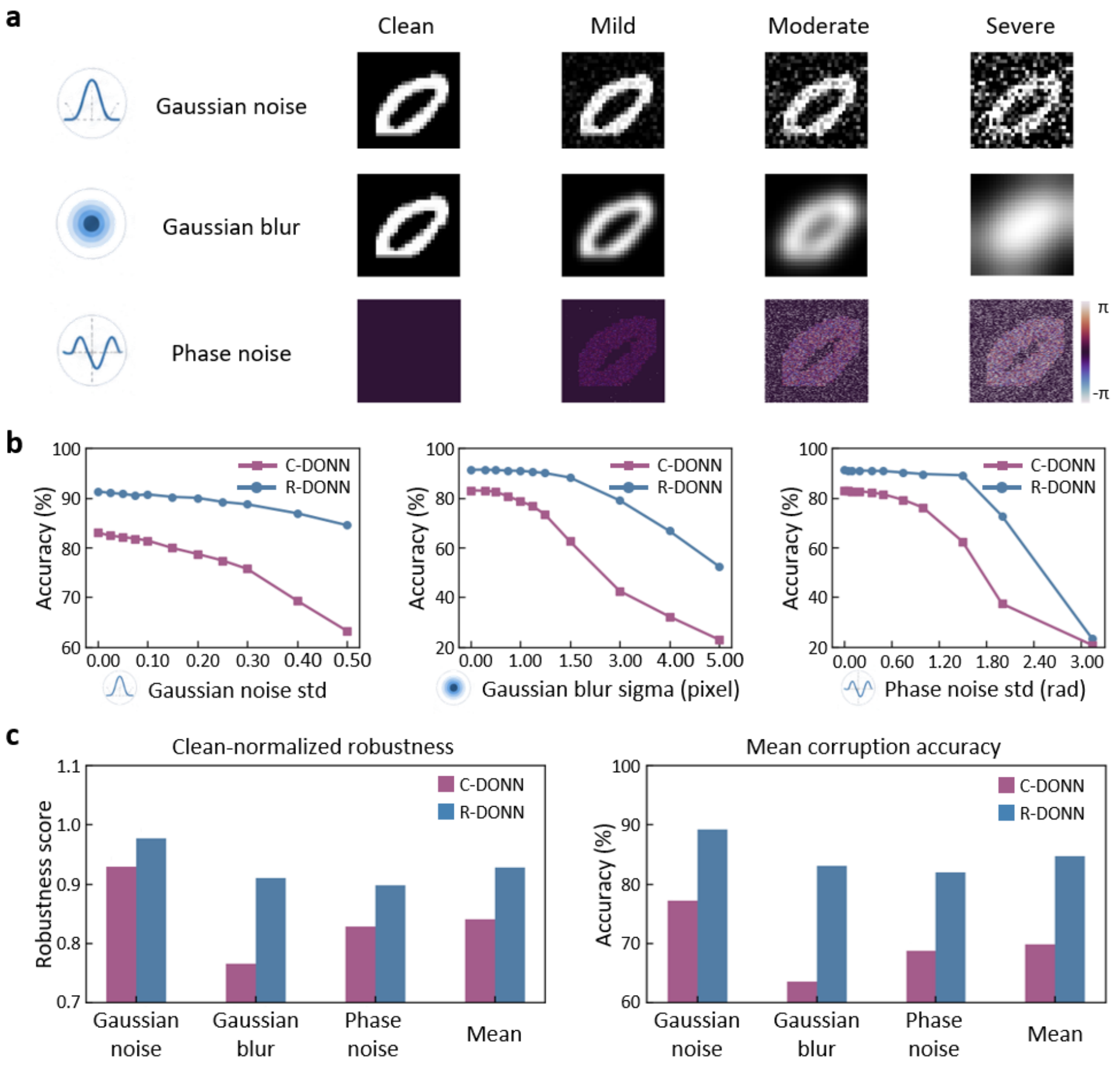

**Fig. 4 | Robustness of the clean-trained R-DONN to diverse unseen input degradations.** **a**, Representative amplitudes under Gaussian noise and blur and phase distributions under phase noise at mild, moderate, and severe levels. **b**, Classification accuracy over 1,000 balanced evaluation patterns as a function of degradation strength. **c**, Mean corruption accuracy, averaged over ten nonzero strengths, and the corresponding clean-normalized robustness score.

## Experimental demonstration under holographically degraded inputs

For experimental validation, 15 matched pairs of three-layer optical classifiers for the MNIST digits 0, 2, and 8 were fabricated, using five input patterns per class and 30 devices in total (Fig. 5a). Each device integrated a sample-specific holographic diffractive input element and two classifier layers in a single two-photon-polymerization lithography (TPL) process, which enables reliable fabrication of the multilayer structures[24,35,36]. For each input pattern, the same holographic-element design was duplicated and paired with either the R-DONN or the C-DONN classifier, enabling a matched comparison of the two design methods. The fabricated devices reproduced the pixel geometry, material parameters, and axial configuration used in the corresponding simulations. The enlarged images in Fig. 5a show a representative R-DONN/C-DONN pair and the vertically stacked holographic, first-classifier, and second-classifier layers of an R-DONN device.

The devices were illuminated with $x$-polarized light at 450 nm (Fig. 5b). Illumination power, exposure time, and camera gain were held constant for measurements of the R-DONN and C-DONN devices. To verify the experimentally generated inputs, representative holographic patterns for digits 0, 8, and 2 were compared with the corresponding coupling-aware simulations at the first-classifier input plane (Fig. 5c). The measured intensity patterns preserve the intended digit morphology while exhibiting the reconstruction speckle and background structure that characterize the degraded optical inputs presented to the classifiers. Figure 5d shows representative detector-plane measurements. Because the three detector regions have equal areas, classification by mean intensity is equivalent to classification by integrated energy. For class $c \in \{0,2,8\}$, the plotted detector fraction was calculated as

$$\eta_c = \frac{\bar{I}_c}{\bar{I}_0 + \bar{I}_2 + \bar{I}_8},$$

where $\bar{I}_c$ is the mean intensity within detector region $c$. The background ratio was defined as

$$\eta_{\mathrm{bg}} = \frac{\bar{I}_{\mathrm{bg}}}{\bar{I}_0 + \bar{I}_2 + \bar{I}_8},$$

where $\bar{I}_{\mathrm{bg}}$ is the mean intensity outside the three detector regions. In the representative measurements, the R-DONN concentrates a larger fraction of the detected energy in the correct detector region while exhibiting a lower relative background intensity than the C-DONN. A sliding-window search over the full measured output was also used to identify the detector-sized region $\Omega_{\mathrm{max}}$ with the largest mean intensity, from which $\eta_{\mathrm{max}} = \bar{I}_{\Omega_{\mathrm{max}}}/(\bar{I}_0 + \bar{I}_2 + \bar{I}_8)$ was calculated (Fig. 5e). In the representative R-DONN output, this maximum-response window overlaps the correct detector region, whereas the C-DONN maximum falls within the background. These measurements illustrate how parasitic intensity can compete with the intended detector responses, consistent with the optical-response mismatch introduced by conventional cell-wise design.

Across the 15 balanced holographic inputs, the detector region with the highest mean intensity determined the predicted class. The R-DONN correctly classified 11 of 15 inputs, yielding an experimental accuracy of 73.3%, whereas the C-DONN correctly classified 8 of 15 inputs, corresponding to 53.3% (Fig. 5f). This improvement is consistent with the numerical results, demonstrating the performance advantage of coupling-aware design extends to fabricated optical networks operating under unseen input degradation, despite both networks having been trained exclusively on ideal inputs.

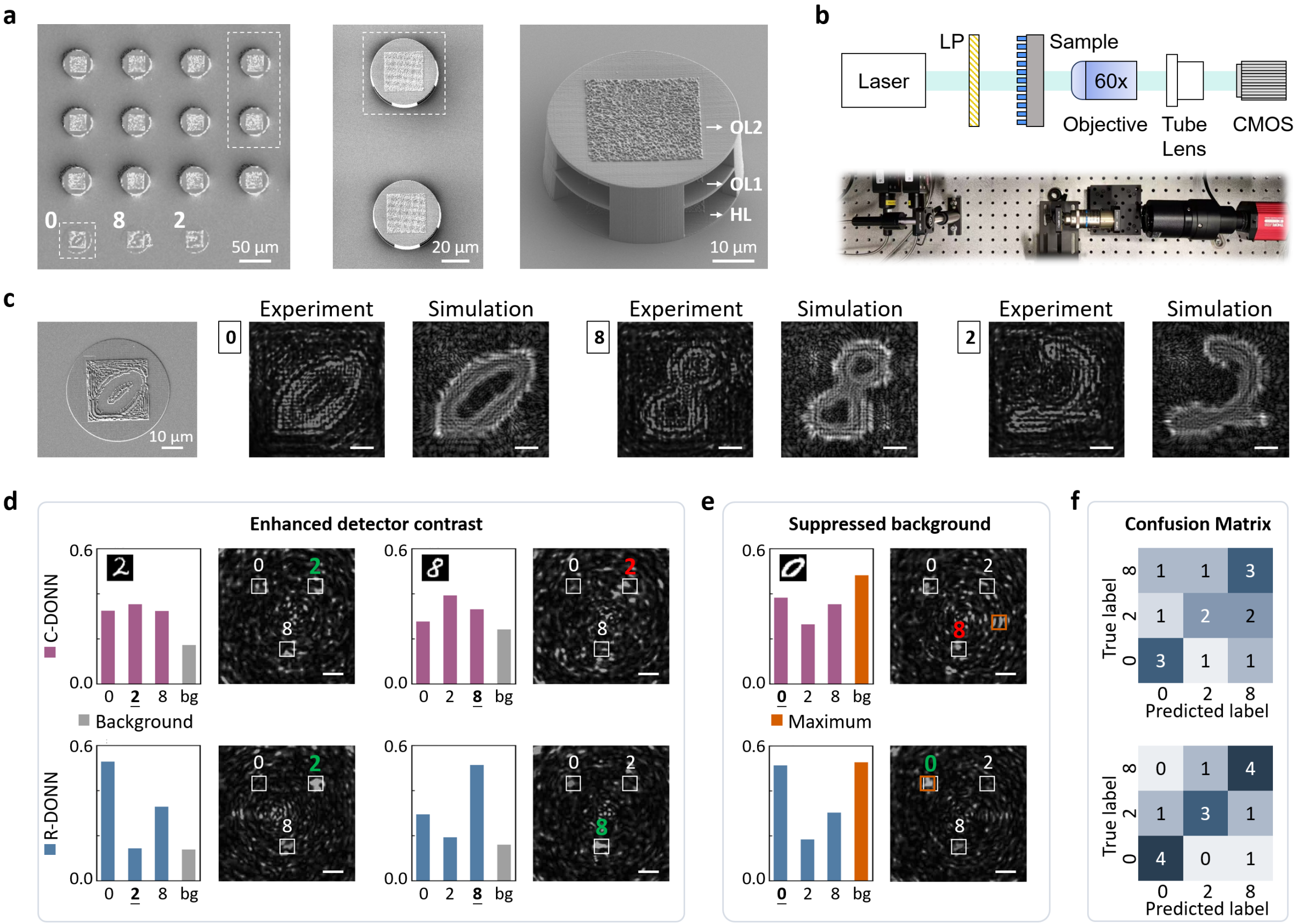

**Fig. 5 | Experimental demonstration of coupling-aware optical inference under holographically degraded inputs.** **a**, Fabricated three-layer devices: device array (left), enlarged matched R-DONN and C-DONN structures (middle), and a vertically integrated R-DONN comprising the holographic input layer (HL) and classifier layers OL1 and OL2 (right). **b**, Optical measurement setup. The detector plane $60\lambda$ after OL2 is relayed by a $60\times$ objective and a 200-mm tube lens onto a CMOS camera. LP, linear polarizer. **c**, Representative holographic input element and measured and coupling-aware simulated input-plane intensities for digits 0, 8, and 2. Scale bar is 5 μm. **d**, Representative measured detector-plane intensities and normalized mean responses of the three detector regions and background. Scale bar is 3 μm. **e**, Detector-sized maximum-response windows. The R-DONN maximum overlaps the correct detector, whereas the C-DONN maximum lies in the background. Scale bar is 3 μm. **f**, Experimental confusion matrices for 15 balanced holographic inputs, yielding accuracies of 53.3% for the C-DONN and 73.3% for the R-DONN.

## Discussion

This study demonstrates that accounting for inter-element coupling during optical design can enhance the robustness of DONNs to input degradations unseen during training. By incorporating inter-element coupling into the differentiable forward model, the R-DONN consistently outperformed an otherwise matched C-DONN under holographic degradation, Gaussian noise, Gaussian blur, and phase noise. The advantage was observed in the five-class holographic simulation, with accuracies of 87.5% versus 63.3%, and was preserved after fabrication in a separate three-class experiment, with accuracies of 73.3% versus 53.3%. The 6.7-fold increase in the C-DONN loss upon coupling-aware reevaluation, together with the full-wave field comparison, indicates that conventional cell-wise optimization can yield solutions that are favorable under the approximate forward model but suboptimal when inter-element coupling is considered. Reducing this model–response mismatch provides a plausible physical explanation for the improved detector separation and reduced sensitivity to unseen input degradations.

Further improvements could extend coupling-aware forward modeling to account for the local complex incident field, vectorial effects, and longer-range optical interactions. Coupling-aware design could also be combined with input augmentation or fabrication-tolerance modeling to further enhance robustness. Evaluation across larger networks, more diverse inference tasks, multiple operating wavelengths, and larger sets of fabricated devices will be important for establishing the scalability and generality of this approach. More broadly, coupling-aware design offers a complementary route toward reliable optical inference when the operating input conditions cannot be fully anticipated during training.

# Methods

## Coupling-aware forward model

Full-wave labels were generated with Ansys Lumerical FDTD for lossless IP-Dip structures on a $SiO_2$ substrate, using automatic mesh settings and perfectly matched layer boundary conditions. Under normally incident, $x$-polarized plane-wave illumination, the complex $E_x$ field was sampled 100 nm above the maximum structural height.

Each $13 \times 13$ structural patch was mapped to a $6 \times 6$ complex field region associated with its target pixel. Finite boundaries were represented by 49 position-specific multilayer perceptrons, with rotations and reflections mapping the remaining boundaries to a canonical upper-left orientation. Each predictor had the architecture 169–512–256–72, with rectified linear units after the first two linear layers and no output activation, and was trained for 200 epochs using Adam with a learning rate of 0.001. A common set of 12,000 randomly generated patches was used for training and 2,000 patches for validation. Unit-stride predictions were tiled into the full complex near field, and the resulting predictor bank $G$ was shared across all diffractive layers. Supplementary Note 1 provides boundary assignments, dataset construction, and field-assembly details.

## DONN architecture and optimization

Zero-padded angular-spectrum propagation was used between successive optical planes. The R-DONN and C-DONN differed only in their modulation models, using coupling-aware complex modulation and independent cell-wise phase modulation, respectively, with all other network, propagation, and optimization settings held identical. The normalized height parameters were initialized randomly within $[0,1]$, optimized for 60 epochs using AdamW with an initial learning rate of 0.01, and clamped to $[0,1]$ throughout optimization.

## Generation of holographically degraded inputs

Holographic input elements were generated using a U-Net inverse module coupled to the frozen forward model $G$[37]. The U-Net was trained once using Adam with an initial learning rate of 0.005 to map target complex-field representations to normalized height profiles; $G$ remained fixed throughout training. Supplementary Note 3 provides the inverse-network architecture, field rearrangement, backward propagation, and reconstruction procedure.

### Device fabrication

The three-layer devices were fabricated monolithically on glass by TPL using a Nanoscribe Photonic Professional GT2 system. A $63\times$ objective with a numerical aperture of 1.4 was operated in dip-in laser lithography mode to print the IP-Dip structures. The devices were written at a laser power of 40 mW. After exposure, the samples were developed sequentially in propylene glycol monomethyl ether acetate for 20 min and isopropyl alcohol for 5 min.

### Optical measurement and experimental classification

The devices were illuminated with 450-nm light from a supercontinuum laser, and a linear polarizer produced $x$-polarized illumination. The detector plane was relayed by a $60\times$ objective and a 200-mm-focal-length tube lens onto a Thorlabs CS126CU CMOS camera. Illumination power, camera exposure time, and gain were held constant between the R-DONN and C-DONN measurements.

## Acknowledgment

The authors acknowledge the financial support from the National Natural Science Foundation of China (No. 22225501, W2412102, and 52421006), the National Research Foundation Competitive Research Programme (CRP) funding of Singapore under award No. NRF-CRP31-0001, RIE2025 MTC Individual Research Grants (IRG) (M24N7c0087) and the RIE2025 Manufacturing, Trade and Connectivity (MTC) Programmatic Fund (M23M2b0056).

## Author Contributions

B.X. conceived the study, performed the experiments, and drafted the manuscript. J.D. and H.X. worked with B.X. on device fabrication and characterization. H.L., Y.M., J.S., R.X., Z.W., and H.X. revised and finalized the manuscript with B.X. All authors contributed to technical discussions. Y.M. and H.L. supervised the project.

# Supplementary Information

Borui Xu[1,2], Ruqiao Xia[1], Jie Deng[1], Ziyu Wang[1], Jielin Sun[3], Haishan Xu[4], Yiyong Mai[4*], Hong Liu[1,5,6*]

[1]Institute of Materials Research and Engineering (IMRE), Agency for Science, Technology and Research (A*STAR), 2 Fusionopolis Way, #08-03, Innovis, Singapore 138634, Singapore
[2]School of Biomedical Engineering, Shanghai Jiao Tong University, Shanghai 200240, China
[3]Institute of Translational Medicine, Shanghai Jiao Tong University, Shanghai 200240, China
[4]State Key Laboratory of Synergistic Chem-Bio Synthesis, School of Chemistry and Chemical Engineering, Shanghai Key Laboratory of Electrical Insulation and Thermal Ageing, Shanghai Jiao Tong University, Shanghai 200240, China
[5]Department of Materials Science and Engineering, National University of Singapore, 9 Engineering Drive 1, #03-09, EA, Singapore 117575, Singapore
[6]School of Materials Science and Engineering, Nanyang Technological University, 50 Nanyang Avenue, Singapore 639798, Singapore

*Correspondence: mai@sjtu.edu.cn; liu_hong@a-star.edu.sg

## Supplementary Note 1. Full-wave training and implementation of the coupling-aware forward model

### 1.1 Selection of the structural-context range

The coupling-aware forward-prediction framework was adapted from our previously reported full-wave-informed modeling approach[1]. The forward-prediction module approximates the complex near field of a target diffractive pixel from a finite neighborhood of structural heights. The neighborhood size needed to capture the dominant in-plane interactions was first determined using a sequence of nested structural environments constructed around a target pixel. When the context radius increased from $r - 1$ to $r$, all previously assigned heights were retained and one new outer ring of randomly generated heights was added. Full-wave simulations then calculated the $x$-polarized complex field in the target-pixel region. This procedure isolates the incremental field change introduced by each additional ring.

Let $E_c^{(r)}$ denote the complex field sampled over the target-pixel region for a context containing $r$ rings of neighboring pixels. The incremental effects on the real and imaginary components were quantified as

$$\Delta_r^{\mathrm{Re}} = \mathrm{MSE}\left[\mathrm{Re}\left(E_c^{(r)}\right), \mathrm{Re}\left(E_c^{(r-1)}\right)\right],$$

and

$$\Delta_r^{\mathrm{Im}} = \mathrm{MSE}\left[\mathrm{Im}\left(E_c^{(r)}\right), \mathrm{Im}\left(E_c^{(r-1)}\right)\right].$$

Fig. S1 presents the convergence analysis for target-pixel heights of 200 and 600 nm. For comparison, it also shows the analytical response used by the conventional model, $A = 1$ and $\phi = 2\pi(n-1)H/\lambda$, as the ideal cell-wise response. For both target heights, the incremental change in the target-region field becomes small beyond six neighboring rings. A context radius of $r = 6$ was therefore selected, corresponding to a $13 \times 13$ height patch containing the target pixel and six surrounding rings on each side. Here, context radius refers to the in-plane neighborhood included in the forward model and should not be confused with the number of cascaded diffractive layers in the DONN.

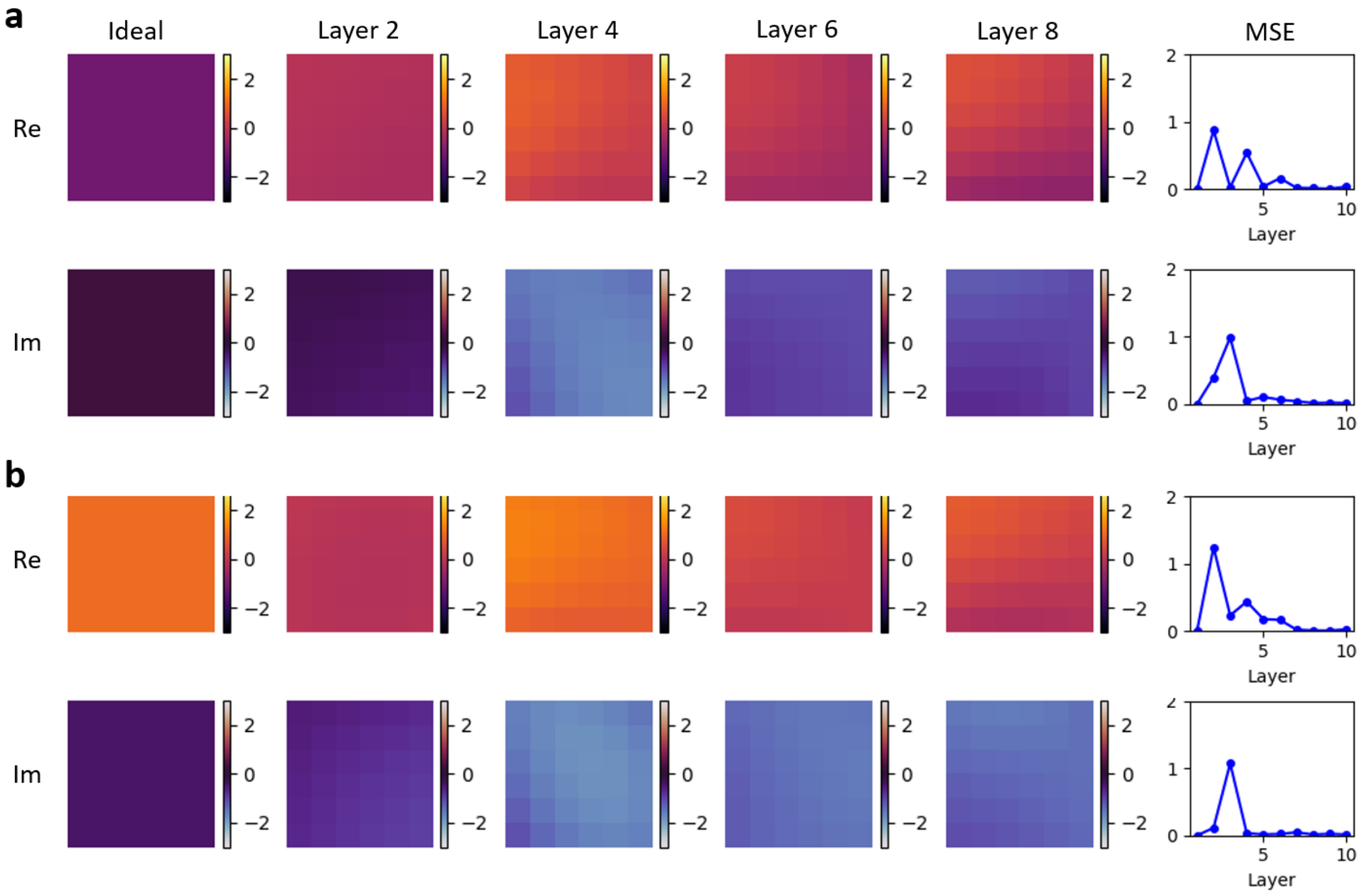

**Fig. S1 Selection of the structural-context radius. a–b**, Real and imaginary components of the target-region field calculated for target-pixel heights of 200 and 600 nm, respectively, as the number of surrounding structural rings increases. The ideal result denotes the conventional analytical response calculated with $A = 1$ and $\varphi = 2\pi(n-1)H/\lambda$. Each enlarged structural environment retains the preceding environment and adds one random outer ring. The plots on the right show the real- and imaginary-component MSEs between fields obtained at successive context radii. The incremental field variation becomes small beyond six surrounding rings, motivating the use of a $13 \times 13$ structural input. Here, “Layer” denotes the number of surrounding structural rings rather than the number of cascaded DONN layers.

## 1.2 Full-wave dataset generation

The diffractive layers consist of square pixels with a lateral size of 400 nm and a continuous variable IP-Dip height $H \in [0,800]$ nm. At the operating wavelength of 450 nm, IP-Dip was modeled as a lossless material with refractive index $n = 1.566$; the available height range therefore spans an analytical phase delay of approximately $0–2\pi^2$. The structures were placed on a $SiO_2$ substrate. Full-wave training labels were generated with Ansys Lumerical FDTD using automatic mesh settings and perfectly matched layer (PML) boundary conditions.

Each simulation used an $x$-polarized incident plane wave and a randomly generated $13 \times 13$ height array as the structural input. The $E_x$ field was sampled on a plane 100 nm above the maximum structural height using a $6 \times 6$ array of point monitors over the target-pixel region. Its real and imaginary components served as the learning targets without field normalization. Before being supplied to the neural predictors, the input heights were scaled linearly from 0–800 nm to $[0,1]$.

A common set of 12,000 structural arrays was used for training, and a separate set of 2,000 arrays was held out for validation. All 49 position-specific predictors described below shared the same structural inputs, whereas the target $6 \times 6$ field region depended on the position assigned to each predictor. The validation structures were excluded from gradient updates.

The predictors were trained under plane-wave illumination. During DONN optimization, the assembled complex response is treated as an incident-field-independent multiplicative modulation mask and multiplied elementwise by the field incident on the corresponding diffractive layer. The model therefore captures the dependence of each pixel response on its in-plane structural neighborhood.

## 1.3 Polarization conversion

The forward-prediction module retains the co-polarized $E_x$ component under x-polarized illumination. To estimate the contribution omitted by this scalar representation, the cross-polarized power fraction in the full-wave evaluation was calculated as

$$\eta_{\perp} = \frac{P_y}{P_x + P_y},$$

where $P_x$ and $P_y$ are the transmitted co- and cross-polarized powers, respectively. The resulting value, $\eta_{\perp} = 0.0332544$, corresponds to 3.33% of the total transverse polarized power in this evaluation. The transmitted response was therefore dominated by the $x$-polarized component represented by G.

## 1.4 Coupling-aware predictor assignment

For pixels sufficiently far from a boundary, the target occupies the central position (7,7) of its $13 \times 13$ structural patch. Near a finite layer boundary, however, centering the window on the target would extend beyond the physical structure. Artificial padding was avoided by shifting the structural window into the valid layer area and selecting a position-specific predictor for the resulting target location within the patch.

The 49 possible target locations in the upper-left $7 \times 7$ portion of a canonical $13 \times 13$ patch are assigned to 49 predictors. Specifically, the upper-left $7 \times 7$ target pixels of a finite layer share the same upper-left $13 \times 13$ structural input, while predictors $1 - 49$ return the fields associated with target positions $(1,1) - (7,7)$, respectively. For a target position $(i,j)$ in the canonical upper-left orientation, indexed from one, the predictor index is

$$m(i,j) = 7[\min(i,7) - 1] + \min(j,7).$$

When the target moves beyond the seventh row or column, the $13 \times 13$ input window translates with it while the predictor index remains fixed at seven along that direction. Predictor 1 therefore represents the corner configuration, predictors 7 and 43 represent the two canonical edge configurations, and predictor 49 represents a target centered in the structural patch. Rotations and reflections map the remaining edges and corners to this canonical upper-left assignment, allowing the same 49 predictors to be reused across the full structure (Fig. S2). The complete predictor bank is denoted by $G = \{G_m\}_{m=1}^{49}$ and shared across all DONN layers.

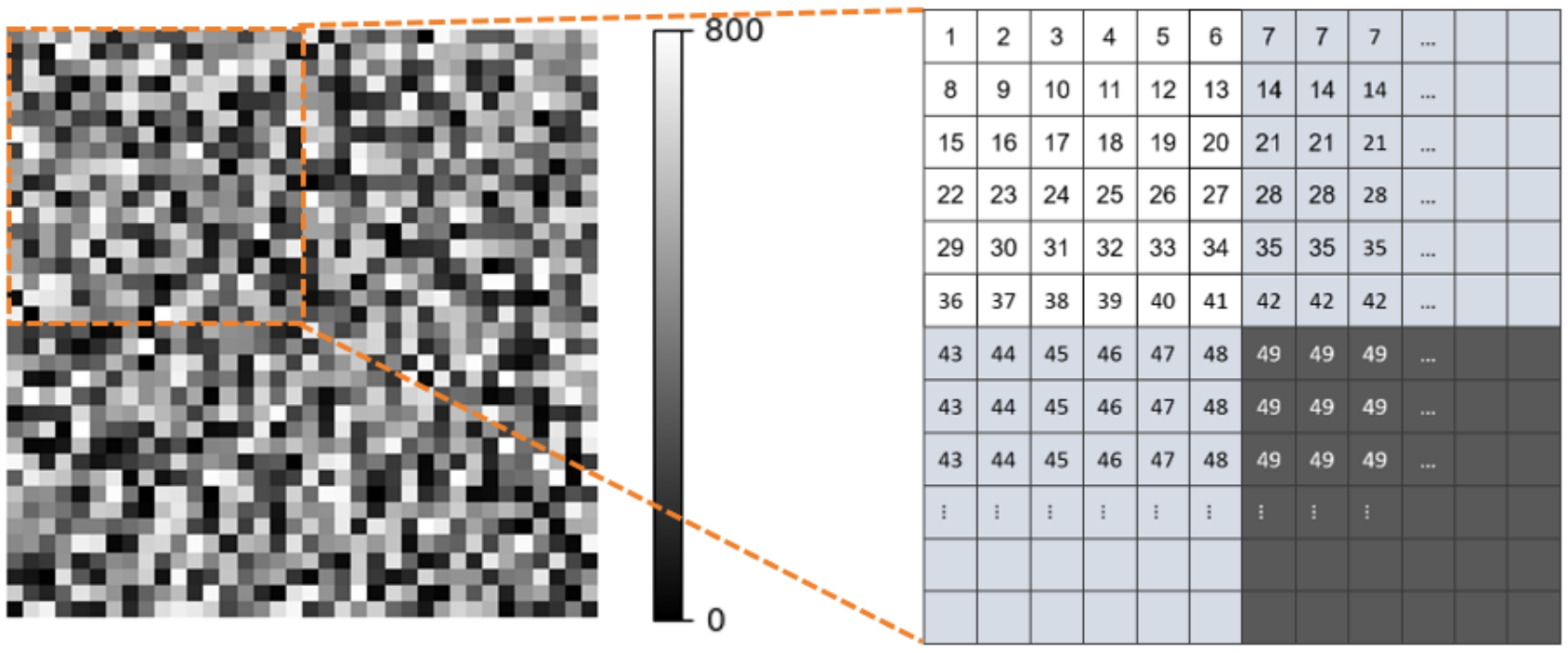

**Fig. S2 Assignment of the 49 position-specific forward predictors.** The left panel shows a representative finite height profile and the $13 \times 13$ structural patch at its upper-left boundary; the right panel shows the corresponding predictor indices. The first $7 \times 7$ target pixels share the same $13 \times 13$ structural input but use predictors $1 - 49$ to extract the fields associated with their respective positions. Repeated indices beyond the seventh row or column indicate translation of the input window with the target pixel. Rotation and reflection map the remaining edges and corners to the displayed canonical orientation.

## 1.5 Predictor architecture, training, and field assembly

Each position-specific predictor $G_m$ is a lightweight multilayer perceptron with the same architecture. The normalized $13 \times 13$ height patch is flattened into a $169 \times 1$ vector and processed as

$$\text{Linear}(169,512) \text{ -- } \text{ReLU} \text{ -- } \text{Linear}(512,256) \text{ -- } \text{ReLU} \text{ -- } \text{Linear}(256,72).$$

No activation is applied after the final linear layer. The 72 outputs are reshaped to $6 \times 6 \times 2$, with the final dimension representing the real and imaginary components of the predicted E_x field. For predictor m, the training objective is

$$\mathcal{L}_m = \frac{1}{2}\left\{\text{MSE}\left[\text{Re}\left(\hat{E}_m\right), \text{Re}\left(E_m^{\text{FDTD}}\right)\right] + \text{MSE}\left[\text{Im}\left(\hat{E}_m\right), \text{Im}\left(E_m^{\text{FDTD}}\right)\right]\right\}.$$

All predictors were optimized for 200 epochs using Adam with a learning rate of 0.001. Fig. S3a reports the loss averaged over the 49 predictors,

$$\overline{\mathcal{L}} = \frac{1}{49}\sum_{m=1}^{49} \mathcal{L}_m$$

The mean training and validation curves reached minima of 0.0666 and 0.2736, respectively. Fig. S3b,c show representative held-out validation examples for predictors 1 and 49. The amplitude and phase maps in these panels were calculated from the predicted real and imaginary field components.

To obtain the response of an $N \times N$ diffractive layer, the structural height profile is sampled with unit stride so that each pixel serves once as the target. This procedure generates $N^2$ local $13 \times 13$ inputs, with the appropriate translated window and position-specific predictor selected near the boundaries. Adjacent structural inputs overlap because they include neighboring targets. Each predictor, however, returns only the $6 \times 6$ field region associated with its target pixel. The output regions therefore do not overlap and can be tiled directly into a $6N \times 6N$ complex near-field distribution. This field defines the complex modulation $W_k = G(S_k)$ of diffractive layer $k$ and is subsequently propagated to the next layer by the angular-spectrum method.

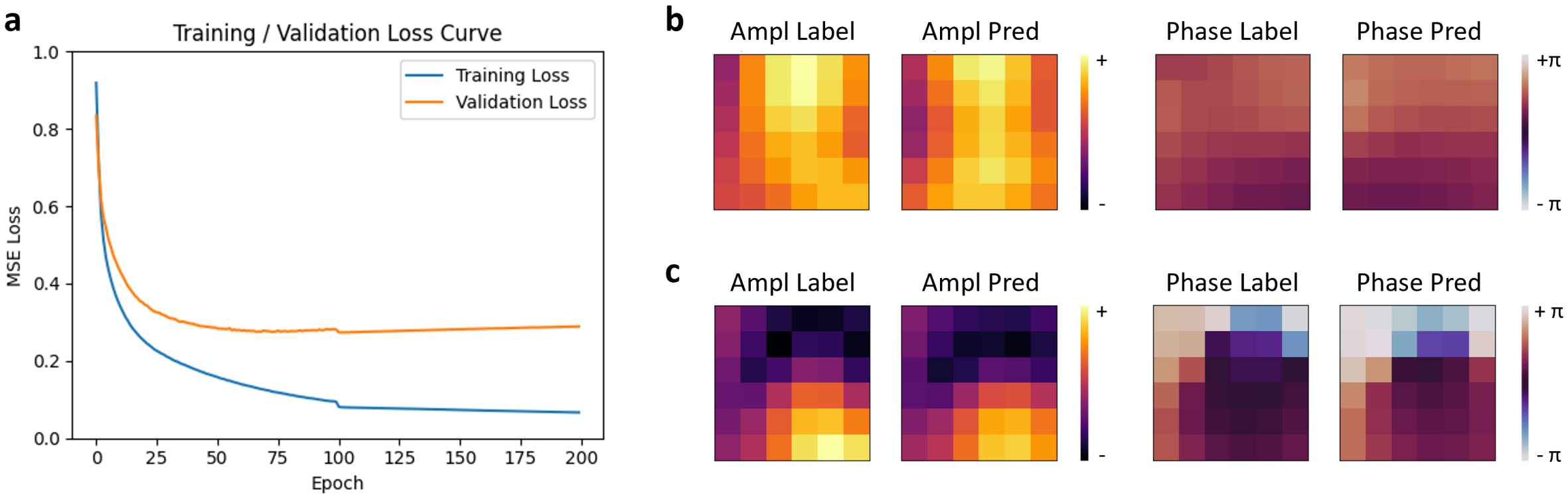

**Fig. S3 Training and validation of the position-specific forward predictors. a**, Training and validation losses averaged over the 49 predictors during 200 epochs. **b,c**, Representative held-out validation examples for predictors 1 and 49, respectively, comparing the FDTD-labeled and predicted amplitude and phase distributions over the $6 \times 6$ target-pixel region.

The representative full-layer comparison in Fig. 2c,d of main text provides an additional system-level validation of the assembled field. Relative to conventional phase-only mapping, the coupling-aware forward model more closely reproduces both the FDTD near field and its propagated intensity distribution. Together, the local held-out validation results and the full-layer example support the use of $G$ as a differentiable structure-to-field surrogate during R-DONN optimization.

# Supplementary Note 2. Quantification of local structural variation in diffractive layers

## 2.1 Structures and nearest-neighbor definition

Local height variation was quantified in the two optimized layers of the C-DONN and R-DONN, the representative random structure used for the full-wave fidelity analysis in Fig. 2 of the main text, and two representative functional diffractive structures: one holographic input element used to generate the degraded fields and an $NA = 0.3$ diffractive lens. Each height map contained $72 \times 72$ pixels and was expressed as normalized height

$$s_p = \frac{H_p}{H_{\max}}, \qquad H_{\max} = 800 \text{ nm},$$

where $p$ indexes a pixel. The two layers of each DONN were analyzed as separate finite arrays, after which their statistics were pooled. Horizontal and vertical nearest-neighbor pairs within each layer formed the undirected four-neighbor edge set $\mathcal{E}_4$. No wraparound edges were introduced at the aperture boundary, and no edges connected the two DONN layers.

The local mean absolute height difference around pixel $p$ was calculated as

$$\ell_{\mathrm{SA}}(p) = \frac{1}{d_p} \sum_{q \in \mathcal{N}_4(p)} |s_p - s_q|,$$

where $\mathcal{N}_4(p)$ is the set of valid four-neighbor pixels and $d_p = |\mathcal{N}_4(p)|$ equals two, three, or four for a corner, edge, or interior pixel, respectively. Fig. S4 shows the physical height maps and corresponding local-variation maps. Both DONN designs exhibit large local variations throughout their apertures, whereas the holographic element and diffractive lens contain extended regions of smaller neighboring height changes.

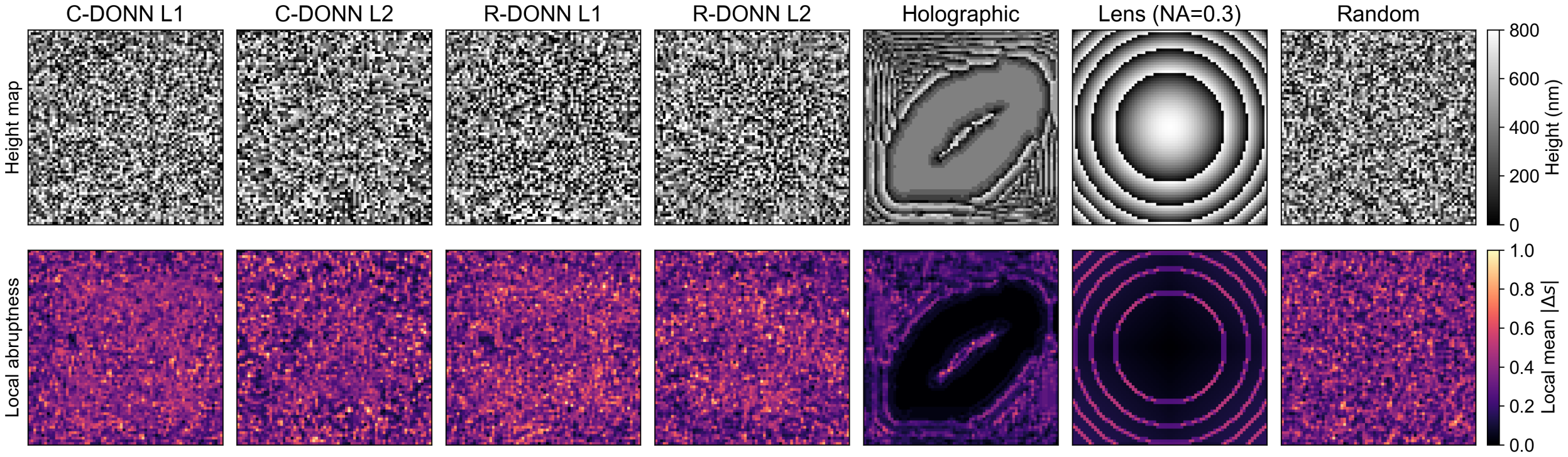

**Fig. S4 Height distributions and local structural variation.** Top, height maps of the two C-DONN layers, two R-DONN layers, a representative holographic diffractive element, and an NA=0.3 diffractive lens. Bottom, corresponding local mean absolute normalized height difference $\ell_{\mathrm{SA}}(p)$ calculated over the valid horizontal and vertical nearest neighbors of each pixel. Heights span 0–800 nm. The narrow rings of high variation in the lens arise from resets in its wrapped height profile.

## 2.2 Threshold-free and threshold-dependent metrics

As a threshold-free measure of overall structural variation, $L_{\mathrm{SA}}$ was defined as

$$L_{\mathrm{SA}} = \frac{1}{|\mathcal{E}_4|} \sum_{\{p,q\} \in \mathcal{E}_4} |s_p - s_q|.$$

Thus, $800L_{\mathrm{SA}}$ nm gives the mean physical height difference between horizontally or vertically adjacent pixels.

For a normalized contrast threshold $\tau$, the contrasting-edge fraction was defined as

$$f_{\mathrm{edge}}(\tau) = \frac{1}{|\mathcal{E}_4|} \sum_{\{p,q\}\in\mathcal{E}_4} \mathbf{1}\left(|s_p - s_q| \geq \tau\right),$$

where $\mathbf{1}(\cdot)$ is the indicator function. This quantity gives the fraction of neighboring pairs with a physical height difference of at least $800\tau$ nm (Fig. S5). The number of contrasting neighbors around each pixel was also calculated as

$$n_c(p;\tau) = \sum_{q\in\mathcal{N}_4(p)} \mathbf{1}\left(|s_p - s_q| \geq \tau\right), \qquad \bar{n}_c(\tau) = \frac{1}{N_{\mathrm{pix}}} \sum_p n_c(p;\tau).$$

Because each undirected pair is incident on two pixels, the two threshold-dependent measures satisfy

$$\bar{n}_c(\tau) = \frac{2|\mathcal{E}_4|}{N_{\mathrm{pix}}} f_{\mathrm{edge}}(\tau).$$

For a finite $72 \times 72$ array, the prefactor is 3.944. The edge fraction therefore expresses the result as a proportion of neighboring pairs, whereas $\bar{n}_c$ gives the mean number of above-threshold neighbors per pixel.

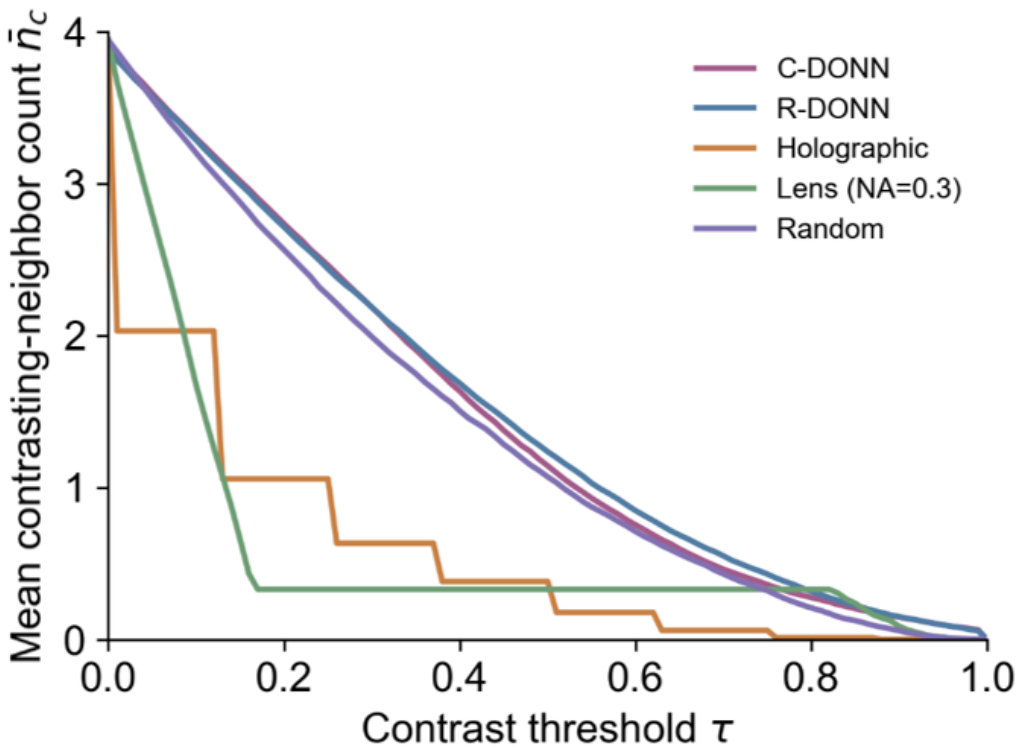

**Fig. S5 Mean number of contrasting neighbors per pixel versus height-difference threshold.** Mean number of horizontal and vertical neighbors per pixel satisfying $|\Delta s| \geq \tau$, plotted as a function of the normalized height-difference threshold $\tau$. For each DONN, neighboring pairs from both optimized layers are pooled. The step-like holographic curve reflects the discrete height levels of the analyzed element, while the plateau in the lens curve at intermediate and high thresholds arises from the narrow reset rings in its wrapped height profile.

### 2.3 Comparison with representative functional diffractive structures

The pooled C-DONN and R-DONN layers yielded $L_{\mathrm{SA}} = 0.3692$ and 0.3773, corresponding to mean adjacent height differences of 295.4 and 301.9 nm, respectively (Table S1). The representative holographic element and $NA = 0.3$ lens yielded $L_{\mathrm{SA}} = 0.1379$ and 0.1473, corresponding to 110.3 and 117.9 nm. Relative to the holographic element and lens, the C-DONN values were 2.68 and 2.51 times larger, while the R-DONN values were 2.74 and 2.56 times larger. This comparison is intended to establish that abrupt local height variation characterizes both task-optimized DONN designs, rather than to distinguish the C-DONN from the R-DONN.

**Table S1. Nearest-neighbor height-variation and spatial-arrangement metrics.** The DONN statistics pool the two layers of each classifier. The random structure is the representative profile used for the full-wave forward-model comparison in Fig. 2 of the main text. Physical height differences are obtained by multiplying normalized differences by 800 nm.

| | $L_{\mathrm{SA}}$ | Mean $\lvert\Delta H\rvert$ (nm) |
| --- | --- | --- |
| C-DONN | 0.3692 | 295.4 |
| R-DONN | 0.3773 | 301.9 |
| Holographic element | 0.1379 | 110.3 |
| Lens (NA = 0.3) | 0.1473 | 117.9 |
| Random structure | 0.3461 | 276.9 |

The random structure used for the full-wave comparison in Fig. 2 yielded $L_{\mathrm{SA}} = 0.3461$, corresponding to a mean adjacent height difference of 276.9 nm. These values are only 6.3% and 8.3% lower than those of the pooled C-DONN and R-DONN layers, respectively. At $\tau = 0.25$, corresponding to a physical adjacent-height difference of 200 nm, the random structure exhibited a contrasting-edge fraction of 57.4% and a mean contrasting-neighbor count of $\bar{n}_c = 2.27$. The corresponding differences from both DONN designs were again below 10%. The threshold-free and representative threshold-dependent measures therefore place the random profile in a local structural-variation regime comparable to that of both optimized DONNs. This quantitative agreement supports its use as an independent disordered test structure in Fig. 2: the comparison probes the structural complexity encountered in the optimized diffractive layers without being specific to either classifier design.

At $\tau = 0.25$, corresponding to a physical height difference of 200 nm, the contrasting-edge fractions were 62.4% for the C-DONN and 61.8% for the R-DONN, compared with 26.8% for the holographic element and 8.4% for the lens. The corresponding mean contrasting-neighbor counts were $\bar{n}_c = 2.463$, 2.439, 1.057, and 0.330, respectively (Table S2). At a 400-nm threshold, the edge fractions remained 29.0% and 31.3% for the C-DONN and R-DONN, compared with 9.7% and 8.4% for the holographic and lens references. Fig. S5 retains the complete threshold curves because no single threshold fully characterizes a wrapped diffractive structure. In particular, the narrow height-reset rings in the lens introduce a small population of very large discontinuities, making its curve locally comparable to a DONN at some high thresholds despite substantially smaller mean, median, and 90th-percentile adjacent differences.

**Table S2. Threshold-dependent structural-contrast metrics.** Thresholds of 0.25 and 0.50 correspond to physical adjacent-height differences of 200 and 400 nm, respectively. The random structure is the representative profile used for the full-wave forward-model comparison in Fig. 2 of the main text.

| $\tau$ | Metric | C-DONN | R-DONN | Holographic element | Lens (NA = 0.3) | Random structure |
| --- | --- | --- | --- | --- | --- | --- |
| 0.25 | $f_{\mathrm{edge}}$ | 62.4% | 61.8% | 26.8% | 8.4% | 57.4% |
| 0.25 | $\bar{n}_c$ | 2.463 | 2.439 | 1.057 | 0.330 | 2.27 |
| 0.50 | $f_{\mathrm{edge}}$ | 29.0% | 31.3% | 9.7% | 8.4% | 27.1% |
| 0.50 | $\bar{n}_c$ | 1.143 | 1.236 | 0.382 | 0.330 | 1.07 |

The comparisons in this note are descriptive and use one representative holographic element and one representative lens rather than populations of either device class. The holographic curve reflects the height discretization of the analyzed design. The lens was evaluated from its physical wrapped height map without smoothing or unwrapping; retaining the reset discontinuities makes the comparison conservative. Finally, $L_{\mathrm{SA}}$, $f_{\mathrm{edge}}$, and $n_c$ quantify local geometry rather than electromagnetic coupling strength. They verify that DONN layers frequently place substantially different pixel geometries next to one another, thereby motivating a neighborhood-aware forward model. They also show that the random profile used in Fig. 2 occupies a structural-variation regime comparable to that of the optimized DONN layers, supporting its use to evaluate forward-prediction fidelity under DONN-like structural complexity. The electromagnetic consequences of replacing the local environment with an independent phase response are evaluated separately through the full-wave field comparisons in Fig. 2 of main text.

## Supplementary Note 3. Full-wave-informed inverse design of holographic input elements

### 3.1 Construction of the target complex fields

The holographic input elements used to generate the degraded validation fields share the physical configuration of the DONN layers. Each element contains a $72 \times 72$ array of 400-nm pixels, with the IP-Dip height continuously constrained to 0-800 nm. The elements operate at 450 nm under $x$-polarized plane-wave illumination and are modeled with the same boundary-aware forward-prediction module $G$ described in Supplementary Note 1.

For each MNIST pattern, the original binarized $28 \times 28$ image was resized directly to $432 \times 432$ by bicubic interpolation. The resized values remained within [0,1] and were used without further normalization as the target amplitude $A_{\mathrm{tar}}^{\mathrm{img}}$; the target phase was set uniformly to zero. The target complex field at the imaging plane was therefore

$$E_{\mathrm{tar}}^{\mathrm{img}} = A_{\mathrm{tar}}^{\mathrm{img}} \exp(i0).$$

The imaging plane coincides with the input plane of the first DONN layer and is located $20\lambda$ after the holographic element. To obtain the complex response required immediately after the element, the target imaging-plane field was propagated backward over this distance using zero-padded angular-spectrum propagation,

$$E_{\mathrm{tar}}^{\mathrm{near}} = \mathcal{P}_{-20\lambda}\left(E_{\mathrm{tar}}^{\mathrm{img}}\right),$$

where $\mathcal{P}_z$ denotes angular-spectrum propagation over distance $z$. This backward-propagated field, rather than the field at the imaging plane, served as the target for the inverse-design module.

Consistent with the output representation of G, the $432 \times 432$ complex field was partitioned into $72 \times 72$ nonoverlapping regions of $6 \times 6$ samples. Within each region, the real and imaginary components were flattened and concatenated to form the 72-channel representation $T \in \mathbb{R}^{72 \times 72 \times 72}$.

## 3.2 Learned inverse-design module

The inverse-design framework combines the pretrained forward-prediction module $G$ with an inverse network $U$ based on a U-Net architecture. To train $U$, random $72 \times 72$ diffractive height profiles were generated by sampling each height independently from a uniform distribution over 0–800 nm. Their corresponding 72-channel complex near-field responses were calculated with $G$ and divided into training and validation sets. The parameters of $G$ remained frozen throughout inverse-network training; gradients propagated through the differentiable forward module, but only the parameters of $U$ were updated.

The U-Net accepts a 72-channel near-field tensor and outputs a single-channel $72 \times 72$ normalized height profile. An initial double-convolution block with 256 channels is followed by three max-pooling downsampling blocks and three bilinear-upsampling blocks with skip connections. Each double-convolution block contains two $3 \times 3$ convolutions, each followed by batch normalization and a rectified linear unit. A final $3 \times 3$ convolution and batch-normalization layer reduce the output to one channel, followed by a sigmoid activation. For an input tensor $T$, the predicted physical height is

$$H = 800\,\mathrm{nm} \times U(T),$$

which enforces the 0–800 nm height range.

For a target tensor $T$, the inverse-designed height profile was passed through the frozen forward module to obtain $\hat{T} = G[800\,nm \times U(T)]$. Both tensors contain unnormalized real and imaginary field samples. The inverse network was trained by applying mean-squared-error loss directly to the two 72-channel tensors,

$$\mathcal{L}_{\mathrm{inv}} = \frac{1}{72N^2} \sum_{i=1}^{N} \sum_{j=1}^{N} \sum_{q=1}^{72} \left(\hat{T}_{ijq} - T_{ijq}\right)^2, \qquad N = 72.$$

The inverse network was optimized using Adam with an initial learning rate of 0.005. It was trained once as a general structure-reconstruction model rather than separately for each holographic target.

## 3.3 Generation and characterization of the degraded inputs

The ideal versions of the 1,000 MNIST validation patterns were used for DONN validation and checkpoint selection. Their holographically reconstructed versions were used only to evaluate inference robustness after checkpoint selection. The inverse U-Net was trained separately on near-field responses predicted from randomly generated height profiles. For each pattern, the backward-propagated target tensor $T_{tar}$ was supplied to the trained U-Net to predict a holographic height profile,

$$H_{\text{holo}} = 800\,\text{nm} \times U(T_{\text{tar}})$$

The complex near-field response was then predicted as $\hat{T}_{near} = G(H_{holo})$, rearranged into a $432 \times 432$ complex field, and propagated forward by $20\lambda$ using the same zero-padded angular-spectrum method,

$$E_{\text{rec}}^{\text{img}} = \mathcal{P}_{20\lambda}\left(\hat{E}_{\text{near}}\right)$$

Because a finite height-modulated element cannot exactly realize every backward-propagated target field, the reconstructed imaging-plane fields contain amplitude deviations, nonuniform phase, speckle, and background energy (Fig. S6). The complete reconstructed complex field $E_{\text{rec}}^{\text{img}}$ was supplied directly to both the R-DONN and C-DONN without power normalization.

Across the 1,000 reconstructed validation inputs, the amplitude error was calculated as

$$\text{MSE}_A = \frac{1}{P} \sum_{p=1}^{P} \left(A_{\text{rec},p} - A_{\text{tar},p}\right)^2,$$

where $P$ is the number of imaging-plane samples. The mean amplitude MSE was 0.06773. To suppress the contribution of phase values in regions with negligible optical amplitude, the phase error was evaluated using the reconstructed amplitude as a spatial weight,

$$\text{MSE}_{\varphi}^{\text{weighted}} = \frac{1}{P} \sum_{p=1}^{P} \left(A_{\text{rec},p}\varphi_{\text{rec},p} - \varphi_{\text{tar},p}\right)^2,$$

where $\varphi_{\text{tar}} = 0$ at the imaging plane. The mean weighted phase MSE was 0.11025. The reconstructed intensity patterns also yielded a mean SSIM of 0.16488 and a mean PSNR of 6.01765 dB. These values quantify the substantial departure of the holographically reconstructed complex fields from the ideal inputs used during DONN optimization.

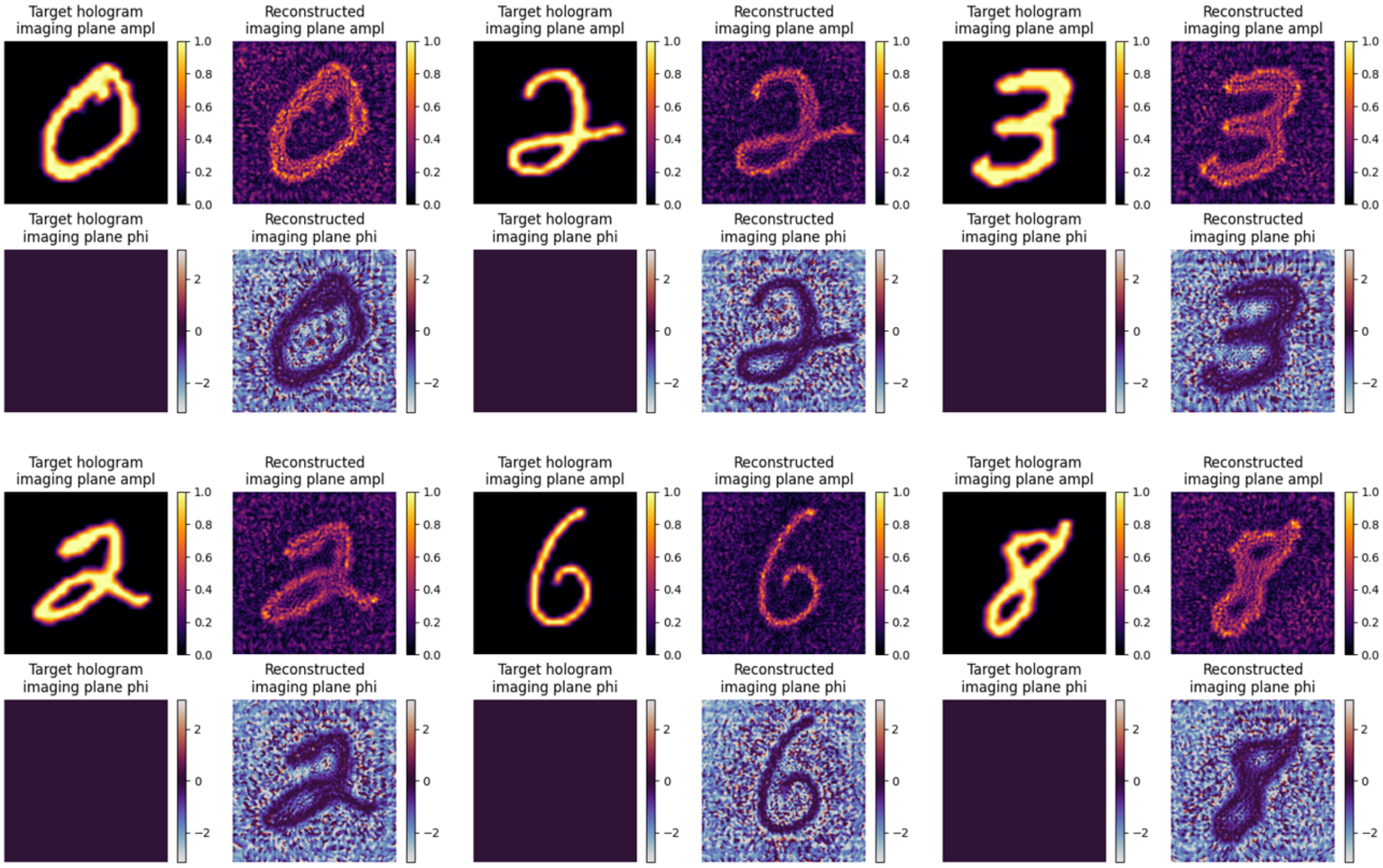

**Fig. S6 Representative target and holographically reconstructed complex fields.** Target and reconstructed amplitude and phase distributions at the DONN input plane for representative digits from the five-class dataset.